\documentclass[conference]{IEEEtran}
\IEEEoverridecommandlockouts

\usepackage{balance}
\usepackage{soul}
\usepackage{url}
\usepackage[noadjust]{cite}
\usepackage[bookmarks=true,hidelinks]{hyperref}
\usepackage{xurl}
\usepackage{graphicx}
\usepackage{textcomp}
\usepackage{xcolor}
\usepackage{array}
\usepackage{tabularx} 
\usepackage{booktabs}
\usepackage{multirow}
\usepackage{seqsplit}
\usepackage{listings}

\usepackage{tcolorbox}
\usepackage{caption} 
\newtcolorbox{rqsummary}{ colback=gray!6, colframe=black!45, boxrule=0.45pt, arc=1pt, left=2pt, right=2pt, top=2pt, bottom=2pt, before skip=0.75em, after skip=0.75em, fontupper=\small }
\usepackage{inconsolata}

\usepackage{listings}
\usepackage{xcolor}
\usepackage{float}
\usepackage{ragged2e}

\usepackage{tikz}
\usetikzlibrary{tikzmark, calc, fit, arrows.meta}

\definecolor{editorPurple}{RGB}{127,0,127}
\definecolor{editorBlue}{RGB}{0,0,180}
\definecolor{editorGreen}{RGB}{0,128,0}
\definecolor{editorGray}{RGB}{245,245,245}
\definecolor{lineGray}{RGB}{120,120,120}

\lstdefinestyle{javastimulus}{
    language=Java,
    basicstyle=\ttfamily\scriptsize,
    keywordstyle=\color{editorPurple},
    stringstyle=\color{editorBlue},
    commentstyle=\color{editorGreen},
    numberstyle=\tiny\color{lineGray},
    numbers=left,
    stepnumber=1,
    numbersep=6pt,
    backgroundcolor=\color{editorGray},
    frame=single,
    rulecolor=\color{lineGray},
    columns=fullflexible,
    keepspaces=true,
    showstringspaces=false,
    breaklines=true,
    tabsize=4,
    captionpos=b,
    float=!tbp,
    aboveskip=3pt,
    belowskip=3pt,
    abovecaptionskip=2pt,
    belowcaptionskip=2pt
}
\newcommand{\code}[1]{\texttt{\seqsplit{#1}}}
\newcolumntype{Y}{>{\raggedright\arraybackslash}X}
\usepackage{enumitem}
\setlist[itemize,enumerate]{noitemsep, topsep=0pt, leftmargin=1.0em}
\setlist{nolistsep}
\usepackage[utf8]{inputenc}
\usepackage{newunicodechar,graphicx}
\DeclareRobustCommand{\okina}{%
  \raisebox{\dimexpr\fontcharht\font`A-\height}{%
    \scalebox{0.8}{`}%
  }%
}
\newunicodechar{ʻ}{\okina}

\newcommand{\RQA}{\textbf{RQ1}: How is ASRS screening status associated with task accuracy, completion time, and confidence?}

\newcommand{\RQB}{\textbf{RQ2}: How is ASRS screening status associated with visual attention to different code structures?}

\newcommand{\RQC}{\textbf{RQ3}: How does visual navigation through code differ by ASRS screening status?}

\begin{document}

\title{Code Reading Among Students With ADHD Symptoms: An Exploratory Eye-Tracking Study}

\author{
\IEEEauthorblockN{Kayla-Marie Torres}
\IEEEauthorblockA{
ktorres2@hawaii.edu \\
University of Hawai\okina i at M\=anoa\\
Honolulu, Hawai\okina i\\
}
\and
\IEEEauthorblockN{Anthony Peruma}
\IEEEauthorblockA{
peruma@hawaii.edu \\
University of Hawai\okina i at M\=anoa\\
Honolulu, Hawai\okina i\\
}
\and
\IEEEauthorblockN{Katy Tarrit}
\IEEEauthorblockA{
katytm7@hawaii.edu \\
University of Hawai\okina i at M\=anoa\\
Honolulu, Hawai\okina i\\
}
}

\maketitle

\begin{abstract}
Research on program comprehension has extensively studied how developers read source code, but has rarely examined how attention-related neurodivergence is associated with code-reading behavior. We conducted an exploratory eye-tracking study with 60 computer science students to examine the relationship between ADHD symptom screening status and code comprehension. Participants were classified using the ASRS v1.1 screener as ASRS-positive, indicating elevated adult ADHD symptoms ($n = 31$), or ASRS-negative ($n = 29$). Participants read Java code snippets while we measured task outcomes, visual attention to code structures, and line-level navigation patterns. Task accuracy, completion time, and self-reported confidence did not differ consistently between groups. However, ASRS-positive participants tended to show lower visual engagement with exception-handling and return-statement lines. Their gaze also tended to be more concentrated on the same code lines, while they revisited a smaller proportion of the lines they viewed. We suggest that behavioral process measures reveal attention-related differences in program comprehension that task performance alone may not capture. Findings inform inclusive programming education, tool design, and software engineering research.
\end{abstract}

\section{Introduction} \label{Section:Introduction}
Program comprehension is a core activity in software engineering \cite{Rajlich2002}. Developers must understand existing code to collaborate with team members, identify and fix defects, incorporate feature updates, and improve codebase quality \cite{Xia2018,Maalej2014,VonMayrhauser1995}. Prior research shows developers spend a substantial portion of their time (58\% - 70\%) on program comprehension tasks \cite{Xia2018,Minelli2015}, highlighting the importance of this activity in the software development lifecycle. %

Despite this importance, code comprehension remains difficult to study because programmers do not read code linearly. Developers use a mix of top-down and bottom-up approaches, guided by their pre-existing knowledge and experience to build a mental model of how the program works \cite{Siegmund2016}. At the level of code reading, developers may scan a snippet to obtain an initial sense of its structure, inspect identifiers and comments for semantic cues, trace control flow through branches and loops, follow data flow through variable definitions and uses, and revisit earlier lines when an interpretation fails \cite{crosbyHowWeRead1990, Peitek2020,Beelders2022,Weber2024}. Eye-tracking studies show that code reading differs from natural-language reading, with gaze patterns varying by expertise, language, task, layout, and code structure \cite{Busjahn2015, peachockInvestigatingEyeMovements2017,aljehaneDeterminingDifferencesReading2021a,Turner2014,Park2024}.

{Program comprehension is a key skill in computing education \cite{Izu2019}, and understanding how students with different attentional profiles engage with source code can reveal variations in their code-reading behavior during instruction.} 
Although there is extensive research on program comprehension, including studies involving computer science students \cite{Wyrich2023,Bidlake2020,Schroter2017,Izu2019,Schulte2010}, {there remains limited understanding of how attention-related differences relate to students' code-reading behaviors and comprehension processes. Understanding these differences is important in computing education, where students develop foundational program comprehension skills. According to the 2024 CRA Data Buddies Survey, 20.4\% of undergraduates and 21.26\% of graduate students in computing-related degree programs reported having an Attention-Deficit/Hyperactivity Disorder (ADHD) related disability \cite{DataBudd49:online}. The relevance of ADHD also extends to the broader software engineering community. In the 2022 Stack Overflow Developer Survey, 7,026 (10.57\%) respondents reported a concentration and/or memory disorder, a category that includes ADHD \cite{StackOve76:online}.}

ADHD is particularly relevant to code comprehension because cognitive models of program comprehension generally assume that individuals possess typical working memory capacity, sustained attention, and inhibitory control \cite{siegmundUnderstandingUnderstandingSource2014,Ivanova2020,shaffer2003applying,VonMayrhauser1995,Shneiderman1979}. However, individuals with ADHD often experience challenges in these areas, specifically, sustaining attention, managing working memory, and exercising inhibitory control, all of which can affect how they approach and understand complex tasks like code comprehension \cite{newmanGetMeGroove2025b, MARTINUSSEN2005, shielsSelfRegulationADHDRole2010, baloghPostErrorSlowingPatients2016, marquardtEventRelatedPotentialERPCorrelates2018, vanmeelAdaptiveControlDeficits2007}. 

Previous studies have explored the workplace experiences of neurodivergent developers, including individuals with ADHD, highlighting challenges they face, their unique strengths, and strategies they use to manage software engineering tasks \cite{morrisUnderstandingChallengesFaced2015, liebelChallengesStrengthsStrategies2024, newmanGetMeGroove2025b}. However, most of these studies rely on surveys and interviews, which may not fully capture the behavioral aspects of how neurodiverse individuals engage with programming tasks. Without behavioral evidence, it is challenging to understand the specific cognitive strategies and problem-solving techniques utilized by neurodiverse developers in software development tasks, such as program comprehension.

Using eye-trackers in program comprehension studies offers a practical solution to the limitations of surveys and interviews, enabling researchers to gain deeper insights into the cognitive processes involved in program comprehension. Prior research using eye-trackers has examined how programmers allocate overt visual attention during software engineering tasks, including program and diagram comprehension, code review, traceability, debugging, UI/UX design, and requirements engineering \cite{Sharafi2015, Obaidellah2018, sharafiPracticalGuideConducting2020a, grabingerEyeTrackingSoftware2024, grabingerCookbookEyeTracking2025}. However, these eye-tracking studies have treated participants as cognitively homogeneous, with the exception of McChesney and Bond's study on dyslexia \cite{mcchesneyEyeTrackingAnalysis2019a}. Therefore, to our knowledge, no previous eye-tracking study of code comprehension has examined programmers who screen positive for elevated ADHD symptoms as a distinct group of participants. These research areas have developed separately, and this study explores this under-researched area.

\subsection{Goal \& Research Questions} \label{Section:Goal}
We present an exploratory eye-tracking study on code comprehension among 60 computer science students. \textit{{We investigate how ADHD symptom screening status relates to students' code comprehension and visual reading behavior to guide programming education and inclusive instructional practices.}} Participants were grouped based on the Adult ADHD Self-Report Scale v1.1 (ASRS-v1.1), with `ASRS-positive' indicating those who screened positive for elevated adult ADHD symptoms and `ASRS-negative' indicating those who did not, reflecting {symptoms within the last 6 months} rather than a clinical diagnosis, detailed in Section \ref{Section:SymptomScreening}. By analyzing task performance, attention to code structures, reading patterns, and visual navigation during code comprehension, we aim to address the following research questions (RQs):

\begin{itemize}
    \item \textbf{\RQA} We examine whether recent ADHD symptoms relate to students' accuracy, completion time, and self-reported confidence.

    \item \textbf{\RQB} Next, we examine whether ASRS screening status is associated with how {students} allocate visual attention across semantically different code-line {structures}. Code structures differ in cognitive operations they require (e.g., tracing control flow, exception handling, and identifying output values). As ADHD symptoms affect attention, memory, and monitoring (\cite{Gray2016,Tian2024}), this structurally aware gaze analysis can reveal whether ASRS status is associated with differences in attention to particular code-line structures.
    
    \item \textbf{\RQC} Finally, because {students trace related code lines non-linearly} rather than in a single pass \cite{Abid2019}, scanpath analysis can reveal whether ASRS-positive and ASRS-negative {students} differ in how repetitively, broadly, and selectively they navigate and reread code.
    
\end{itemize}

\subsection{Contributions}
This study advances research on neurodiversity, program comprehension {and computing education} by:
\begin{itemize}
    \item Presenting the first empirical eye-tracking study of ADHD symptoms in program comprehension.  
    
    \item Providing quantitative behavioral evidence that ASRS screening status is not consistently associated with final task outcomes (RQ1), {while identifying exploratory} differences in the code-reading process (RQ2 and RQ3).
    
    \item Offering a line-level and structure-level characterization of how ASRS-positive and ASRS-negative participants allocate visual attention and navigate code during comprehension.
    
    \item Including a publicly available reusable study artifact (\cite{Artifact}) containing the code stimuli, areas of interest definitions, scanpaths, a dataset of anonymized participant eye-tracking and questionnaire data, and analysis scripts to support replication and extension studies.
\end{itemize}

\section{Related Work} \label{Section:RelatedWork}

\subsection{Eye-Tracking in Software Engineering}

{Prior eye-tracking research has examined how programming expertise influences visual attention during code comprehension.} Bednarik studied debugging in novices and experts with multiple code representations, revealing that novices rely more on visual representations while experts focus on code and output \cite{Bednarik2012}. Aljehane et al. found that novices explored a wider range of code elements during Java bug fixing, whereas experts focused on fewer elements \cite{aljehaneDeterminingDifferencesReading2021a}. Al Madi et al. noted that novices spend more time on longer code elements and re-fixate more often, unlike experts, who skip more elements \cite{almadiNoviceExpertAnalysis2021}. Crosby et al. reported that experienced programmers focused on critical code regions, whereas novices struggled to distinguish relevant from irrelevant areas \cite{crosby2002roles}.

{Other eye-tracking studies have investigated how programmers move through source code and allocate visual attention across code lines.} Peitek et al. used eye tracking to examine how programmers read code, finding that less linear code caused more vertical and jumping gaze movements \cite{Peitek2020}. Beelders used eye tracking to analyze source-code reading on a line-by-line basis, finding that programmers' attention and transitions were not evenly distributed across lines, suggesting that line-level gaze analysis can reveal which parts of code readers treat as more relevant during comprehension \cite{Beelders2022}. Peterson et al. studied 17 students reading C++ snippets and observed that gaze transitions frequently occurred between nearby lines, with fixation time concentrated on a small set of lines  \cite{petersonVisuallyAnalyzingStudents2019}. Turner et al. noted different fixation behaviors on buggy lines among 38 students, although accuracy and completion time showed no significant differences \cite{Turner2014}. 

{Eye-tracking studies have also examined visual attention during software engineering tasks, including code summarization, debugging, and code review.} Abid et al. conducted eye-tracking analyses of developers summarizing Java methods in Eclipse. They found that developers focused on method bodies, call terms, and control-flow-related terms, with experts revisiting method bodies more as method size increased \cite{Abid2019}. In a follow-up study, they used gaze behavior to assess mental models, revealing that both experts and novices engaged more in bottom-up reading, though novices spent more time on it than experts \cite{abidUsingDeveloperEye2019}. Uwano et al. used eye tracking to study five programmers reviewing code for defects, discovering that longer initial scan times led to quicker defect detection \cite{uwanoAnalyzingIndividualPerformance2006}. Sharif et al. replicated this study with 15 programmers and found similar results, noting that longer initial scans were linked to faster defect detection and greater visual effort on defect-related lines \cite{sharifEyetrackingStudyRole2012}. Begel and Vrzakova used eye tracking to study 35 software engineers during code reviews, showing evidence about how reviewers visually inspect code \cite{Begel2018}. Kevic et al. used iTrace to study 22 developers performing realistic change tasks, finding that they focused on few task-relevant lines and that gaze captured finer-grained task context than interaction data \cite{Kevic2015}. 

{Other studies investigate how code structure and presentation influence visual processing and comprehension.} Park et al. used eye tracking to assess source-code readability, finding that reduced nesting decreased reading time and increased confidence, while the effects of avoiding do-while loops had weaker and less consistent effects \cite{Park2024}. Sharif and Maletic used eye tracking to compare \texttt{camelCase} and \texttt{under\_score} identifier styles, finding that identifier naming style can affect comprehension during code reading \cite{Sharif2010}. Rodeghero et al. used eye tracking to have professional programmers summarize Java methods, finding that gaze data could identify code elements important for summaries, especially method signatures and call-related information \cite{rodegheroImprovingAutomatedSource2014}. {Code-reading behavior thus varies with expertise, task, and structure.}

\subsection{Neurodiversity in Software Engineering}
Morris et al. studied neurodiverse software engineers’ workplace experiences, identifying challenges with communication, focus, time management, interruptions, and task fit, and support needs such as clearer expectations, flexible work practices, reduced distractions, and greater awareness of neurodiversity \cite{morrisUnderstandingChallengesFaced2015}. Newman et al. found that ADHD programmers reported challenges related to cognition, time management, distraction, communication, and task alignment \cite{newmanGetMeGroove2025b}. Liebel et al. conducted a qualitative case study of software engineers with ADHD and their managers \cite{liebelChallengesStrengthsStrategies2024}. They found that ADHD engineers faced challenges in task organization, time estimation, sustained attention, collaboration, and health, but also reported strengths in creativity, problem-solving, and forward thinking. Verma et al. analyzed the 2022 Stack Overflow Developer Survey, revealing that ADHD engineers, in particular, reported more interruptions while waiting for answers and less interaction with others outside of their team \cite{Verma2025}. Kasatskii et al. found that perceptual load in IDEs affects programming efficiency for developers with ADHD symptoms differently based on their profiles, suggesting that adjustable IDE settings could better support neurodiverse programmers \cite{Kasatskii2023}. {Goelzer et al. proposed a socio-technical research design examining how communication, coordination, and cooperation influence the experiences of developers with ADHD \cite{Goelzer2026}. Their approach includes ASRS-based screening, but focuses on workplace collaboration rather than code comprehension.}

McChesney and Bond conducted a study to examine how dyslexia impacts the eye movements and code comprehension of programmers, using eye-tracking technology with 28 undergraduate students \cite{mcchesneyEyeTrackingAnalysis2019a}. The authors found that programmers with dyslexia did not consistently exhibit longer or more frequent fixations compared to their peers without dyslexia. Additionally, there was no significant difference in overall code comprehension between the two groups. {Kimball and Prabhu eye-tracked engineering students with and without ADHD during convergent and divergent design tasks \cite{Kimball2026}. They found no significant differences between the ADHD groups, although eye movements varied by task type. Unlike our study, their work examined design cognition rather than source-code comprehension.} {Stern et al. examined eye movements during natural-language reading among adults with and without ADHD \cite{Stern2024}. They observed more frequent repeated reading of words among participants with ADHD. These findings link ADHD to reading gaze behavior, although natural-language and code reading differ.}

\subsection{Positioning of This Study}
This study is positioned at the intersections of neurodiversity research, empirical program comprehension, {and computing education,} addressing an underexplored gap in understanding how {students} with ADHD symptoms engage with source code. Eye-tracking research in software engineering has shown that gaze varies with expertise, task, and code structure, but has predominantly treated readers as a cognitively uniform population. In contrast, research on ADHD in software engineering has documented developers' challenges, strengths, and support needs but has rarely directly measured source-code reading behavior. Although McChesney and Bond's work on programmers with dyslexia remains, to our knowledge, the only eye-tracking study of code comprehension to examine a neurodivergent group, it is important to note that dyslexia differs from ADHD in terms of cognitive processing \cite{Shanahan2006,Dhar2008}. {ADHD eye-tracking research has focused on design cognition and natural-language reading, while software engineering research has explored ADHD-related experiences and screening. However, they do not explore how ADHD symptom screening status affects attention to code structures and line-level navigation during program comprehension.} Our exploratory study helps bridge this gap using line-level gaze analysis to compare students who screen positive and negative for elevated ADHD symptoms across task outcomes (RQ1), attention to code structures (RQ2), and scanpath-level navigation (RQ3).

\begin{lstlisting}[caption={Code Snippet 1: runtime exception}, style=javastimulus, label={Listing:code_s1}]
import java.util.ArrayList;
import java.util.Collections;
import java.util.List;

public class Fruit {
    public static void main(String[] args) {
        List<String> fruits = new ArrayList<>();
        fruits.add("apple");
        fruits.add("banana");
        fruits.add("orange");        
        fruits.add("cherry");
        Collections.sort(fruits);
        Collections.reverse(fruits);
        System.out.println(fruits.get(4));  
    }
}  // Line 14: IndexOutOfBoundsException
\end{lstlisting}

\begin{lstlisting}[caption={Code Snippet 2: exception handling}, style=javastimulus, label={Listing:code_s2}]
import java.util.Random;

public class StringHandling {
    public static void main(String[] args) {
        int randomNumber = new Random().nextInt(10); 
        System.out.println(randomNumber);
        String str = randomNumber % 2 == 0 ? "Hello, World!" : null;
        System.out.println(str);
        try {
            System.out.println(str.length()); 
        } catch (NumberFormatException e) {  
            System.out.println("An exception occurred");
        } finally {
            System.out.println(str);
        }  
    }  // Line 10: NullPointerException occurs if the number is odd;
}  // Line 11: the catch block does not handle it.
\end{lstlisting}

\begin{lstlisting}[caption={Code Snippet 3: longest string}, style=javastimulus, label={Listing:code_s3}]
public class MainClass {
    public static void main(String args[]) {
        String[] a = {"mazda","nissan","audi","bmw"};
        System.out.println(b(a));
    }
    private static String b(String[] a) {
        String c = "";
        for (int i = 0; i < a.length; i++) {
            if (a[i].length() > c.length()) {
                c = a[i];
            }
        }
        return c;
    }
}  // Output: "nissan"
\end{lstlisting}

\begin{lstlisting}[caption={Code Snippet 4: string traversal}, style=javastimulus, label={Listing:code_s4}]
public class MainClass {
    public static int function(String s) {
        int l = 0;
        boolean p = true;
        for (int i = s.length() - 1; i >= 0; i--) {
            if (s.charAt(i) != ' ') {
                l++;
            } else {
                if (l > 0){
                    p = false;
                    return l;
                }
            }
            if (!p) break; 
        }
        return l;
    }

    public static void main(String[] args) {
        System.out.println(function("Hello World"));
    }
}  // Output: "5"
\end{lstlisting}

\begin{lstlisting}[caption={Code Snippet 5: array manipulation}, style=javastimulus, label={Listing:code_s5}]
public class MainClass {
    public static void main(String[] args) {
        String[] arr1 = {"dog", "cat", "rat"};
        String[] arr2 = {"lion", "tiger", "wolf"};
        int len = arr1.length;
        boolean wrk = true;
        String[] arr3 = new String[len * 2];
        String rev = new StringBuilder(arr1[0]).reverse().toString();
        for (int i = 0; i < len && wrk; i++) {
            arr3[i] = arr1[i];
            arr3[len + i] = arr2[i];
            wrk = !arr1[i].equals(arr2[i]);
        }
        String[] tempArr = wrk ? arr3.clone() : arr3;
        System.out.print(arr3[1]);
    }
}  // Output: "cat"
\end{lstlisting}

\section{Study Design} \label{Section:Method}

We conducted an IRB-approved, quasi-experimental, between-subjects study comparing the eye-movement patterns of computer science students scoring ASRS-positive and ASRS-negative during code comprehension. All participants completed several identical code comprehension tasks under the same conditions. {Furthermore, the author's prior experience in accessibility and health research guided the study protocol.} We elaborate on our study procedure in detail below.

\subsection{Participants}
\label{Section:Participants}
A convenience sampling approach was utilized to select participants for this study, consisting of university students enrolled in the computer science program at the University of Hawai\okina i at M\=anoa who had prior exposure to Java. This included both undergraduate and graduate students, recruited through various channels such as departmental mailing lists, student instant messaging platforms, flyers, and in-class announcements. To encourage participation, some course instructors offered extra credit, while students not enrolled in those classes received a \$5 food voucher. Participants were not excluded for wearing glasses or contact lenses, provided that the eye tracker could be calibrated successfully.

\subsection{ADHD Symptom Screening}
\label{Section:SymptomScreening}
To classify participants, {we administered only the six-item Part A screener of the Adult ADHD Self-Report Scale v1.1 (ASRS-v1.1)~\cite{KESSLER2005};} {the full ASRS-v1.1 checklist contains 18 items.} ASRS-v1.1, developed with the World Health Organization, {assesses self-reported ADHD symptoms over the preceding six months.} The checklist instructions emphasize that the measure is intended to support further clinical evaluation rather than provide a diagnosis. Thus, ASRS status indicates {recent} elevated adult ADHD symptoms, not a clinical diagnosis.

Participants were classified into ASRS-positive and ASRS-negative screening groups based on their ASRS-v1.1 Part A scores. We use these labels to refer to ADHD symptom screening status, not clinical ADHD diagnosis. We scored the six Part A screener items using the 0--24 summed scoring method described by Kessler et al. \cite{KESSLER2005}. Each Part A item was coded on a five-point scale (Never = 0, Rarely = 1, Sometimes = 2, Often = 3, Very Often = 4), and the six items were summed to produce a total score ranging from 0 to 24. Participants scoring $\geq$ 14 on Part A were assigned to the ASRS-positive group, and those scoring $<$ 14 to the ASRS-negative group. We selected the standard binary Part A $\geq 14$ rule as this approach is widely used \cite{dasPopulationbasedStudyAttention2012, oerbeckAdultADHDSymptoms2019, stickleyAttentiondeficitHyperactivityDisorder2017, stickleyAttentiondeficitHyperactivityDisorder2019, estevezPrevalenceAssociatedFactors2014, svedlundSymptomsAttentionDeficit2017}, allows for transparent formation of comparison groups, and aligns with our aim to compare code-reading behavior between students who screened positive versus negative for adult ADHD symptoms. Participants were not informed about their ASRS screening score or group {to avoid potentially influencing their code-reading behavior.}

\begin{table}[H]
\centering
\caption{Code stimuli used in the study. LOC = lines of code excluding blank lines; CC = cyclomatic complexity.}
\label{Table:CodeStimuli}
\vspace{-2mm}
\begin{tabularx}{\columnwidth}{
@{}
l
>{\hsize=.70\hsize}Y
>{\hsize=1.6\hsize}Y
r
r
>{\hsize=.70\hsize}Y
@{}
}
\toprule
\textbf{} & \textbf{Concept} & \textbf{Description} & \textbf{LOC} & \textbf{CC} & \textbf{Task} \\
\midrule
 & Lists / indexing
   & Sorting and reversing a list with incorrect indexing causing \code{IndexOutOfBoundsException}
   & 13 & 1 & Bug identification \\

 & Exception handling
   & Mismatched \code{catch} block involving \code{NullPointerException}
   & 13 & 3 & Bug identification \\

 & Arrays / loops
   & String array traversal to find the longest string using loops and conditionals
   & 10 & 3 & Output prediction \\

 & String parsing
   & Loop-based parsing to compute the length of the last word in a string
   & 15 & 5 & Output prediction \\

 & Nested control flow
   & Array merging and string reversal involving nested control flow and condition checks
   & 14 & 4 & Output prediction \\
\bottomrule
\end{tabularx}
\end{table}

\subsection{Code Stimuli} \label{Section:CodeStimuli}
Participants reviewed five Java code snippets and answered one comprehension question per snippet. We selected Java due to its widespread use in university curricula \cite{murphyAnalysisIntroductoryUniversity2016} and its high familiarity among our target population. The snippets were created by the authors, focusing on programming concepts commonly studied in code-comprehension research. 

As shown in Listings\footnote{{Comments in green in the code listings were not shown to participants.} } \ref{Listing:code_s1}, \ref{Listing:code_s2}, \ref{Listing:code_s3}, \ref{Listing:code_s4}, and \ref{Listing:code_s5}, the snippets were designed to target core programming concepts spanning control flow, data structures, string manipulation, and exception handling, consistent with constructs commonly used in code comprehension research~\cite{siegmundUnderstandingUnderstandingSource2014}. These constructs were selected to reflect programming concepts that students in the target population were likely to have encountered in introductory or intermediate programming coursework \cite{Rodrigo2013,Brown2022}.

Following established guidelines for eye-tracking studies of program comprehension~\cite{Sharafi2015}, each snippet was constrained to a single screen to ensure that all code remained visible simultaneously and gaze data could be reliably mapped to specific code regions. The code snippets included line numbers, and each statement was presented on a separate line. {The snippets were presented in a fixed order.}

As shown in Table~\ref{Table:CodeStimuli}, the five code snippets ranged from 10 to 15 lines of code (excluding blank lines), with a mean of 13 lines. The cyclomatic complexity ranged from 1 to 5. Snippet \#1 contained a runtime exception caused by incorrect list indexing (\texttt{IndexOutOfBoundsException}). Snippet \#2 had incorrect exception handling caused by a mismatched \texttt{catch} block. Snippets \#3 through \#5 were free of defects and required participants to predict the program's output.

Comprehension was evaluated using two types of tasks that corresponded to the defect status of each snippet. For the two snippets containing defects ({Listings} \ref{Listing:code_s1} \& \ref{Listing:code_s2}), participants performed bug-identification tasks to locate the source of the fault. This approach was based on defect detection methods typically used in eye-tracking studies \cite{uwanoAnalyzingIndividualPerformance2006,Turner2014,sharifEyetrackingStudyRole2012}. For defect-free snippets (Listings \ref{Listing:code_s3}--\ref{Listing:code_s5}), participants predicted program output to assess bottom-up comprehension \cite{siegmundUnderstandingUnderstandingSource2014,gopsteinUnderstandingMisunderstandingsSource2017}.

The comprehension questions were formatted as single-choice questions, providing various answer options\footnote{The answer options are provided in our artifact package \cite{Artifact}.}. The question was displayed immediately below the code snippet. After selecting an answer, participants were instructed to rate their confidence on a 5-point Likert scale, with the following options: Not at all confident, Slightly confident, Somewhat confident, Fairly confident, and Completely confident. An ``N/A'' option was available for those who chose ``I don't know'' as their answer to the comprehension question.

\subsection{Survey Design}\label{Section:SurveyDesign}
Qualtrics was utilized to construct and host the survey questionnaire and code stimuli. The questionnaire consisted of three parts. The first part comprised the {six-item} ASRS-v1.1 {Part A screener},  while the second part captured participant demographic data. Finally, the third part contained images of each code snippet and its corresponding comprehension question (described in~\ref{Section:CodeStimuli}). Code snippets were displayed as embedded images within the Qualtrics survey to preserve formatting and enable consistent AOI mapping across participants. The complete questionnaire and code stimuli are available in the supplementary artifact package \cite{Artifact}.

\subsection{Apparatus} \label{Section:Apparatus}
\subsubsection{Location}
The study took place in a well-lit, windowless room with just the participant and two investigators present.

\subsubsection{Eye Tracker}
Eye movements were recorded using the Gazepoint GP3 HD Eye Tracker \cite{Gazepoint_EyeTracker:online}, a research-grade device widely used in academic and medical research \cite{Gazepoint_Publications:online}. The device samples at 150 Hz to minimize tracking loss and provides an accuracy of 0.5--1.0 degrees of visual angle. The code stimuli and survey questionnaire were displayed on a 20.1-inch diagonal monitor at a resolution of 1680$\times$1050 pixels and a refresh rate of 60 Hz. Participants were seated approximately 35 cm from the display, and the eye tracker was positioned directly below the monitor on its supplied tripod. Before each experiment, the eye tracker was calibrated individually for each participant using Gazepoint Control software (v6.10.0). Gazepoint Analysis software (v6.10.0) was used to manage the experiment, to control the eye tracker, and define AOIs.

\subsection{Pilot Testing} \label{Section:PilotTesting}
Following best practices in human subject and eye-tracking research, we conducted a pilot run to identify potential issues in the study procedure before collecting the final data set~\cite{sharafiPracticalGuideConducting2020a,Kitchenham2002}. Five students from the target population participated to evaluate the study duration, the readability of the code stimuli, the clarity of the task instructions and comprehension questions, and the eye-tracker setup. {Three of the five pilot students had ADHD, and their feedback informed refinements to task instructions, code readability, and laboratory setup.}

The pilot led to several refinements: (1) we added a practice code snippet before the main tasks so that participants could become familiar with the eye-tracking setup, stimulus presentation, and response format before the experimental activity, (2) we adjusted the laboratory setup, including room lighting, monitor position, and chair placement, and (3) we used the pilot gaze data to test the export, AOI mapping, and analysis procedures before applying them to the final dataset. This ensured that gaze data linked correctly to the intended code-line AOIs and that we could compute the dependent measures. Pilot responses and gaze data were used only to refine the study materials and procedure and were not included in the final analysis. {The students involved in pilot testing did not participate in the main study.}

\subsection{Procedure}
Participants first provided informed consent and completed the background questionnaire and ASRS v1.1 screening items, and were not shown their ASRS score or group assignment. They were then seated at the eye-tracking workstation, where the investigator calibrated the eye tracker before beginning the code-reading task. Participants whose calibration consistently failed (n=1) were excused and excluded from the final analysis.

Participants were instructed to read each Java snippet carefully and answer one comprehension question per snippet. To familiarize participants with the task format, each participant completed a practice trial using a sample code snippet before the main experimental trials. The practice trial was not included in the analysis. Each participant then completed five code-reading trials. In each trial, a Java snippet was displayed on screen while eye movements were recorded, {with its comprehension question shown immediately below the code. After this screen, the confidence question was displayed.} All participants were shown the same five code snippets in fixed order. As the task was brief, no scheduled breaks were included during the experimental trials; however, participants could stop participating at any time. After completing the task, participants were compensated for their participation.

\subsection{Data Analysis} \label{Section:StudyDesign:Analysis} 
Our analysis utilized quantitative techniques commonly employed in software engineering eye-tracking studies~\cite{Sharafi2015,Obaidellah2018,sharafiPracticalGuideConducting2020a,grabingerCookbookEyeTracking2025}. We examine the relationship between ASRS screening status and three key aspects of code comprehension: task-level outcomes (RQ1), visual attention to code structures (RQ2), and visual navigation patterns during code reading (RQ3). ASRS screening status served as a between-subjects factor.

For RQ1, we compared ASRS-positive and ASRS-negative participants on task accuracy, response time, and self-reported confidence for each snippet. For RQ2, we compared the groups on AOI-based gaze measures aggregated by functional code-line category {(Figure \ref{fig:aoi-example})}. For RQ3, we compared scanpath and transition measures derived from line-level fixation sequences.

{Gazepoint Control identified fixations during recording~\cite {gazepointAnalysisManual}, and we subsequently exported them as fixation-level CSV files. During fixation-level data preparation, we retained only records marked as valid by Gazepoint's fixation validity flag.  
Our analysis scripts applied no additional minimum fixation-duration threshold or outlier exclusion. AOI viewing durations were taken from Gazepoint Analysis exports, and response times were analyzed without outlier removal.}

\begin{figure}[H]
\centering
\begin{lstlisting}[
  language=Java,
  basicstyle=\ttfamily\scriptsize,
  commentstyle=\color{gray},
  numbers=none,
  xleftmargin=0.5em,
  aboveskip=4pt,
  belowskip=4pt,
  escapeinside={!}{!},
  columns=fullflexible,
  keepspaces=true
]
// Import Statement
!\tikzmark{s1}!import java.util.ArrayList;!\tikzmark{e1}!
!\tikzmark{s2}!import java.util.Collections;!\tikzmark{e2}!
!\tikzmark{s3}!import java.util.List;!\tikzmark{e3}!

// Class Declaration
!\tikzmark{s4}!public class Fruit {!\tikzmark{e4}!
    // Method Declaration
    !\tikzmark{s5}!public static void main(String[] args) {!\tikzmark{e5}!
        // Collection Declaration
        !\tikzmark{s6}!List<String> fruits = new ArrayList<>();!\tikzmark{e6}!
\end{lstlisting}

\begin{tikzpicture}[remember picture, overlay]
  \foreach \i in {1,2,3,4,5,6} {
    \draw[
      red,
      semithick,
      rounded corners=1pt
    ]
    ([xshift=-2pt, yshift=1.3ex]pic cs:s\i)
    rectangle
    ([xshift=2pt, yshift=-0.2ex]pic cs:e\i);
  }
\end{tikzpicture}

\caption{Line-level AOIs and their code-categories. Red rectangles denote individual code-line AOIs, while gray comments identify their corresponding categories.}
\label{fig:aoi-example}
\end{figure}

Descriptive statistics and non-parametric inferential tests were used to compare ASRS-negative and ASRS-positive participants across measures of questionnaire responses, performance, AOI-level gaze, and scanpath. This approach was necessary due to violations of the assumption of normality (Shapiro-Wilk test: $p < 0.05$). Between-group comparisons were conducted using Mann--Whitney U tests, with rank-biserial correlation ($r_{rb}$) reported as the effect size. Fisher's exact test was used for binary accuracy outcomes due to small sample sizes, with odds ratios (OR) and 95\% confidence intervals reported as effect sizes. Kruskal--Wallis H tests were applied for comparisons involving more than two groups. Statistical significance was set at $\alpha = 0.05$. {To account for multiple testing in RQ2, we applied the Benjamini--Hochberg false discovery rate (FDR) correction to 42 comparisons across 14 code-line categories and three gaze measures. We report unadjusted and FDR-adjusted p-values, interpreting results that do not survive correction as exploratory.} Results should be interpreted as hypothesis-generating, and effect sizes are reported alongside $p$-values to support evaluation of practical significance independent of sample-size-dependent thresholds. RQ-specific methods are detailed in the results.

{To assess potential confounding by Java experience, we conducted two exploratory post-hoc sensitivity analyses involving Snippet \ref{Listing:code_s2} accuracy (RQ1), the gaze metrics reported in Table \ref{tab:gaze-differences} (RQ2), and recurrence rate (RQ3). We repeated the RQ2 and RQ3 comparisons after excluding participants with less than one year of Java experience. We also modeled Snippet \ref{Listing:code_s2} accuracy and selected gaze outcomes using ASRS status and an indicator for less than one year of Java experience.}

\begin{figure*}[!t]
    \centering
    \includegraphics[width=\textwidth]{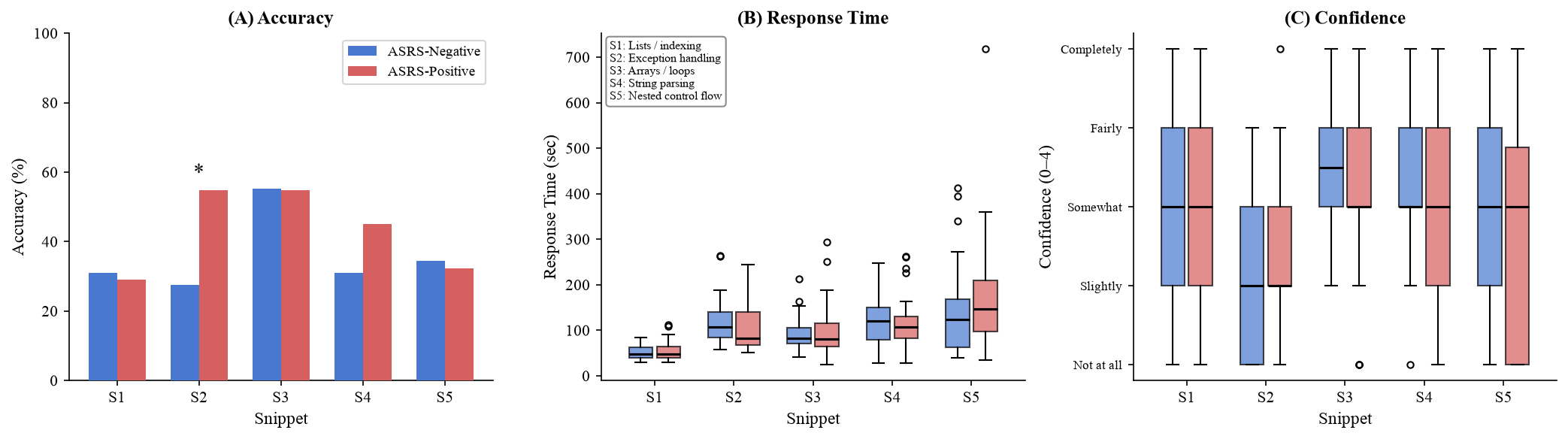}
    \vspace{-6mm}
    \caption{
    Task-level comprehension outcomes by code snippet and ASRS screening group (RQ1).\\
    \textit{Note:} The asterisk indicates the only significant between-group accuracy difference, observed for Snippet \#2 ($p < 0.05$).
    }
    \label{fig:TaskPerformance}
\end{figure*}

Given the final sample of 29 (ASRS-negative) and 31 (ASRS-positive) participants, we conducted a sensitivity power analysis to characterize the minimum detectable effect size. At $\alpha = 0.05$ (two-tailed) and 80\% power, Mann--Whitney U tests could detect effects of approximately Cohen's $d \geq 0.74$, corresponding to medium-to-large effects~\cite{Cohen2013}. For Fisher's exact tests, {a 25-percentage-point difference at a 50\% baseline accuracy rate corresponded to approximately 44\% power, while a difference of approximately 35 percentage points was required to achieve 80\% power. Thus, power to detect smaller group differences was limited, and nonsignificant results do not establish equivalent performance.}

We built custom Python scripts and used established packages, such as NumPy and SciPy, to analyze the data \cite{Park2021-ix,Blanco-Silva2015-ak,Idris2013-pu}.

\section{Results}
\label{Section:results}
In total, we recruited 61 participants, but had to exclude one participant whose eye-tracker calibration consistently failed. \textbf{Of the final 60 participants, 29 were classified as ASRS-negative and 31 ASRS-positive}, based on our ADHD symptom screening process, described in Section \ref{Section:SymptomScreening}. Participants were primarily male (67\%), with most being seniors (50\%) and having 1 to 2 years of Java experience (52\%). Complete demographic data are available in our artifact package \cite{Artifact}.

\subsection*{\RQA}

\subsubsection*{\textbf{Approach}}
To answer RQ1, we compared ASRS-negative ($n=29$) and ASRS-positive ($n=31$) participants across three task-performance measures for each of the five code snippets: \textbf{(1)} accuracy, measured by whether the participant answered the comprehension question correctly (e.g., identifying a defect or predicting the program's output); \textbf{(2)} response time, measured from stimulus onset to page submission in seconds; and \textbf{(3)} self-reported confidence, measured on a 5-point ordinal scale ranging from ``not at all confident'' to ``completely confident.'' Because accuracy was binary, we used Fisher's exact tests to compare ASRS groups for each snippet. We used Mann–Whitney U tests for non-normally distributed response times and ordinal confidence ratings.

\subsubsection*{\textbf{Results}}
Figure~\ref{fig:TaskPerformance} summarizes accuracy, response time, and confidence across the five snippets by ASRS screening group. {Corresponding accuracy rates were 30.0\%, 41.7\%, 55.0\%, 38.3\%, and 33.3\%. Participants answered a mean of 1.98 out of five questions correctly (median = 2, SD = 1.52, range = 0--5).} {Across all participants, mean response times for Snippets \#1--\#5 were 53.2, 112.3, 95.7, 117.9, and 164.9 seconds, respectively.} Overall, we found no consistent difference between ASRS groups in task accuracy, response time, or self-reported confidence. As shown in Figure~\ref{fig:TaskPerformance} (A), accuracy did not differ significantly between ASRS-positive and ASRS-negative participants for four of the five code snippets (all $p \geq 0.30$). The only exception was Snippet \#2, which involved identifying an incorrect \texttt{catch} block (\texttt{NumberFormatException} instead of \texttt{NullPointerException}). For this snippet, ASRS-positive participants had {approximately three} times the odds of answering correctly compared to ASRS-negative participants ({conditional OR = 3.12, exact 95\% CI [0.96, 10.89]}; Fisher's exact $p = 0.04$), with 55\% of ASRS-positive participants answering correctly compared to 28\% of ASRS-negative participants. As the only significant result across five accuracy comparisons, this finding suggests a snippet-specific difference rather than a general accuracy advantage.

Response-time patterns also did not show consistent group differences. As shown in Figure~\ref{fig:TaskPerformance} (B), response times varied by snippet, with later and more complex snippets generally showing wider variability. However, ASRS-positive and ASRS-negative participants did not differ significantly in response time for any of the five snippets (all $p > 0.08$). This suggests that the two groups completed the comprehension tasks in comparable amounts of time.

Self-reported confidence followed a similar pattern. As shown in Figure~\ref{fig:TaskPerformance} (C), confidence ratings were broadly similar across ASRS groups. Most snippets had median confidence ratings around ``somewhat confident'' while Snippet \#2 showed lower confidence overall, with both groups reporting a median confidence of ``slightly confident.'' Thus, although Snippet \#2 produced the only difference in accuracy between groups, both groups also appeared to perceive this task as relatively difficult.

To check whether accuracy differences could be explained by programming background, we compared total comprehension accuracy across Java experience levels and academic levels. Total accuracy was the number of snippets answered correctly out of five. Participants reported one of four Java experience levels: $<=$ 1 year ($n=13$), 1--2 years ($n=31$), 3--5 years ($n=15$), or $\geq$ 10 years ($n=1$). Participants also reported one of six academic levels, ranging from Freshman through PhD. Since total accuracy scores were non-normally distributed (Shapiro--Wilk, $p<0.001$), we used Kruskal--Wallis H tests. Accuracy did not differ by Java experience ($H=1.35$, $p=0.72$) or academic level ($H=7.88$, $p=0.16$). Within our sample, reported programming background did not clearly explain the observed RQ1 patterns.

{\textbf{Java-experience sensitivity analysis.} We repeated the Snippet \#2 accuracy comparison after excluding students with less than one year of Java experience. The difference remained, with 65.0\% of ASRS-positive students answering correctly compared to 29.6\% of ASRS-negative students ($p = 0.021$). The difference also remained significant after adjusting for Java experience ($p = 0.011$), while novice experience was not significantly associated with accuracy ($p = 0.083$).}

\begin{rqsummary}
\noindent\textbf{RQ1 Summary.} ASRS screening status was not consistently associated with differences in task accuracy, response time, or self-reported confidence. The only task-level difference appeared in Snippet \#2, where ASRS-positive participants answered the exception-handling question correctly more often than ASRS-negative participants. However, because this was a single snippet-specific result, we treat it as exploratory.
\end{rqsummary}

\subsection*{\RQB} 
\subsubsection*{\textbf{Approach}} 
To answer RQ2, we examined whether ASRS screening status was associated with differences in visual attention to semantically different code structures. We defined each line of code as a \textbf{line-level area of interest (AOI)}{, as illustrated in Figure~\ref{fig:aoi-example}}. 
An AOI is a predefined region of the visual stimulus for which gaze measures are calculated; in source-code studies, AOIs may be defined at different levels of detail, including tokens, lines, or larger code regions~\cite{sharafiPracticalGuideConducting2020a,grabingerCookbookEyeTracking2025}. Similar to Chen et al. \cite{Chen2024}, each line of code across the five Java snippets was assigned to one of 14 functional-semantic categories, including exception handling, return statements, method calls, console output, conditional branches, loops, object declarations, and import statements. These categories were intended to capture the programming role of each line rather than only its syntactic form. Two authors independently categorized each line (Cohen's $\kappa = 0.78$), resolving disagreements through discussion.

For each AOI we extracted two gaze measures from the Gazepoint Analysis' AOI reports~\cite{gazepointAnalysisManual}: time viewed (total gaze duration within an AOI, in seconds) and fixation count (number of fixations within an AOI, whether they occurred in one visit or across many). A \textbf{fixation} is a period during which the eyes remain on a location in the stimulus, allowing visual information to be processed~\cite{sharifTrackingDevelopersEyes2016, sharafiPracticalGuideConducting2020a, grabingerCookbookEyeTracking2025}. A \textbf{revisit} occurs when a participant looks at an AOI, looks away, and then looks at the same AOI again; each revisit adds at least one fixation, but many fixations can occur without any revisit. {Revisit counts were computed from each
participant's fixation sequence rather than from the Gazepoint AOI report export, as the export's revisit count was not fixation-based.} These measures commonly quantify visual attention and effort in code-comprehension eye-tracking studies ~\cite{Sharafi2015, Obaidellah2018, sharafiPracticalGuideConducting2020a}.

\begin{table*}[!t]
\centering
\caption{{Code-category gaze metrics (time viewed (s) / revisits (\#) / fixations (\#)) by ASRS screening group (RQ2).}}
\label{tab:gaze-differences}

\setlength{\tabcolsep}{4pt}
\renewcommand{\arraystretch}{1.20}

\resizebox{\textwidth}{!}{%
\begin{tabular}{@{}lccccc@{}}
\toprule
\textbf{Category} &
\textbf{ASRS-neg. median} &
\textbf{ASRS-pos. median} &
\textbf{$r_{\mathrm{rb}}$} &
\textbf{$p$} &
\textbf{$p_{\mathrm{BH}}$} \\
\midrule

Assignment
& 12.79 / 71 / 89
& 11.41 / 51 / 62
& $-0.139$ / $-0.135$ / $-0.137$
& 0.3591 / 0.3747 / 0.3668
& 0.6053 / 0.6053 / 0.6053 \\

Class Declaration
& 8.20 / 43 / 55
& 10.80 / 51 / 65
& $0.083$ / $0.062$ / $0.077$
& 0.5842 / 0.6841 / 0.6149
& 0.8173 / 0.8173 / 0.8173 \\

Collection Declaration
& 14.13 / 59 / 87
& 19.99 / 94 / 129
& $0.166$ / $0.141$ / $0.159$
& 0.2737 / 0.3513 / 0.2935
& 0.6049 / 0.6053 / 0.6053 \\

Conditional Branch
& 12.22 / 60 / 69
& 8.19 / 45 / 57
& $-0.228$ / $-0.199$ / $-0.197$
& 0.1313 / 0.1878 / 0.1929
& 0.4597 / 0.5064 / 0.5064 \\

Conditional Initialization
& 7.46 / 31 / 44
& 4.69 / 24 / 33
& $-0.212$ / $-0.190$ / $-0.220$
& 0.1599 / 0.2084 / 0.1450
& 0.4798 / 0.5150 / 0.4684 \\

Console Output
& 20.19 / 88 / 121
& 15.28 / 64 / 94
& $-0.248$ / $-0.248$ / $-0.271$
& 0.1006 / 0.1005 / 0.0722
& 0.4484 / 0.4484 / 0.4334 \\

Exception Handling
& 2.38 / 10 / 15
& 1.18 / 3 / 6
& $-0.408$ / $-0.412$ / $-0.369$
& {\textbf{0.0068} / \textbf{0.0062} / \textbf{0.0142}}
& 0.1426 / 0.1426 / 0.1986 \\

Import Statement
& 2.50 / 12 / 17
& 3.21 / 14 / 20
& $0.047$ / $0.096$ / $0.070$
& 0.7617 / 0.5292 / 0.6463
& 0.8203 / 0.7937 / 0.8173 \\

Loop
& 14.98 / 69 / 93
& 11.29 / 57 / 70
& $-0.097$ / $-0.154$ / $-0.149$
& 0.5247 / 0.3108 / 0.3252
& 0.7937 / 0.6053 / 0.6053 \\

Method Call
& 11.38 / 55 / 72
& 10.26 / 44 / 59
& $-0.170$ / $-0.230$ / $-0.244$
& 0.2609 / 0.1275 / 0.1068
& 0.6049 / 0.4597 / 0.4484 \\

Method Declaration
& 22.86 / 113 / 151
& 28.73 / 126 / 170
& $0.055$ / $0.020$ / $0.061$
& 0.7226 / 0.8999 / 0.6896
& 0.8202 / 0.9219 / 0.8173 \\

Object Declaration
& 14.26 / 70 / 91
& 13.12 / 63 / 83
& $0.077$ / $-0.001$ / $0.041$
& 0.6150 / 1.0000 / 0.7900
& 0.8173 / 1.0000 / 0.8295 \\

Primitive Declaration
& 14.10 / 73 / 85
& 19.73 / 85 / 117
& $0.059$ / $0.048$ / $0.061$
& 0.7005 / 0.7560 / 0.6896
& 0.8173 / 0.8203 / 0.8173 \\

Return
& 1.55 / 7 / 10
& 1.16 / 4 / 8
& $-0.330$ / $-0.287$ / $-0.283$
& {\textbf{0.0286}} / 0.0565 / 0.0607
& 0.3000 / 0.4248 / 0.4248 \\

\bottomrule
\end{tabular}%
\vspace{5mm}
}

\vspace{1mm}
\parbox{\textwidth}{%
\footnotesize\raggedright
\textit{Note.} Values within each cell are ordered as time viewed (s) / revisits (\#) / fixations (\#). Medians are based on per-participant category totals aggregated across five code snippets. $r_{\mathrm{rb}}$ = rank-biserial correlation; $p$ = unadjusted Mann--Whitney U test p-value; $p_{\mathrm{BH}}$ = Benjamini--Hochberg-adjusted p-value across 42 comparisons. {\textbf{Bold} p-values indicate nominal significance ($p < .05$) before multiple-comparison correction. Four comparisons were nominally significant, but none remained significant after Benjamini--Hochberg FDR correction ($p_{\mathrm{BH}} < .05$).}
\par
}

\end{table*}

\subsubsection*{\textbf{Results}}

Table~\ref{tab:gaze-differences} {presents all 42 comparisons across 14 code-line categories and three gaze measures. Of these, 25 showed negative rank-biserial correlations, indicating greater visual engagement among ASRS-negative participants. The largest observed differences were in exception-handling and return-statement lines. However, none of the comparisons remained statistically significant after applying the Benjamini--Hochberg false discovery rate (FDR) correction. We therefore interpret these findings as exploratory directional patterns rather than statistically confirmed group differences.}

\noindent\textbf{Exception handling.} This category, showing the strongest and most consistent group difference, corresponds to the \texttt{try-catch-finally} block in Snippet \#2 (lines 9--14), where the caught exception type (\texttt{NumberFormatException}) does not match the thrown exception (\texttt{NullPointerException}), i.e., the flaw participants were asked to identify. ASRS-negative participants viewed these lines longer (median = 2.38 seconds vs. 1.18 seconds), produced more fixations on them (median = 15 vs. 6), and revisited them more often (median = 10 vs. 3) than ASRS-positive participants. Thus, ASRS-negative participants showed greater visual engagement with exception-handling code across all three gaze measures.

\noindent\textbf{Return statements.} Return lines (e.g., \texttt{return c;} in Snippet \#3 and \texttt{return l;} in Snippet \#4) showed a nominal difference in time viewed ({unadjusted $p = 0.029$, BH-adjusted $p = 0.300$}), with ASRS-negative participants spending longer on these lines than ASRS-positive participants (median = 1.55 vs. 1.16 seconds).

\noindent\textbf{Other categories.} Console-output lines (e.g.,  \texttt{System.out.println(...)}, present in all five snippets) and conditional branches (e.g., \texttt{if (a[i].length() > c.length())} in Snippet \#3) showed greater ASRS-negative engagement, but differences were nonsignificant.

{\textbf{Java-experience sensitivity analysis.} After excluding students with less than one year of Java experience, the four nominally significant gaze comparisons showed the same direction and similar or larger effect sizes. When we adjusted for Java experience, novice status was not significantly associated with any of these gaze measures (all $p > 0.23$).}

{\textbf{ASRS-score sensitivity analysis.} We also compared participants with the lowest and highest ASRS scores (first and fourth quartiles). The gaze patterns showed similar directions, with a stronger effect for time spent viewing return statements ($r_{rb} = -0.43$ compared to $-0.33$ in the full sample). These findings remain exploratory but suggest that the observed pattern was not solely due to the ASRS screening cutoff.}

\begin{rqsummary}
\noindent\textbf{RQ2 Summary.} ASRS-negative participants showed greater visual {engagement} to exception-handling code and spent more time viewing return-statement lines. {However, no RQ2 comparison survived FDR correction;} these exploratory patterns require replication.
\end{rqsummary}

\begin{table*}
\centering
\caption{Visual navigation metrics comparing ASRS-negative and ASRS-positive participants (RQ 3).}
\vspace{-2mm}
\label{tab:navigation-metrics}
\setlength{\tabcolsep}{3.0pt}
\renewcommand{\arraystretch}{1.12}
\begin{tabularx}{\textwidth}{@{}p{0.14\textwidth} p{0.22\textwidth} r r r r X@{}}
\toprule
\textbf{Metric} & \textbf{What it captures} & \textbf{ASRS-neg.} & \textbf{ASRS-pos.} & \textbf{\textit{p}} & \textbf{$r_{rb}$} & \textbf{Interpretation} \\
\midrule
Scanpath length 
& Total code-line visits per snippet 
& $M=129.9$ 
& $M=130.3$ 
& $0.482$ 
& $-0.11$ 
& No difference in overall scanning volume. \\ \midrule

Forward transition rate 
& Proportion of transitions toward higher line numbers 
& $M=0.511$ 
& $M=0.511$ 
& $0.690$ 
& $-0.06$ 
& Identical directionality, with approximately 51\% of transitions moving forward. \\ \midrule

Regression distance 
& Mean lines jumped per backward transition 
& $M=2.83$ 
& $M=2.90$ 
& $0.988$ 
& $0.00$ 
& No difference in backward jump distance. \\ \midrule

Trigram diversity 
& Proportion of unique three-step subsequences 
& $M=0.670$ 
& $M=0.665$ 
& $0.690$ 
& $-0.06$ 
& Similar micro-level reading patterns. \\ \midrule

Transition entropy 
& Shannon entropy of line-to-line transitions 
& $M=5.480$ 
& $M=5.217$ 
& $0.067$ 
& $-0.27$ 
& Lower for ASRS-positive participants in three of five snippets: \#2, \#3, and \#4 each reached $p<.05$, suggesting more repetitive individual transition patterns. \\ \midrule

Recurrence rate 
& Proportion of all possible pairs of visits in a reading sequence that involve the same code line (categorical RQA \cite{andersonRecurrenceQuantificationAnalysis2013})
& $M=0.109$ 
& $M=0.119$ 
& $0.020^{*}$ 
& $0.35$ 
& ASRS-positive participants showed greater repetition in their gaze patterns, with their gaze more concentrated on the same code lines. \\ \midrule

Revisit breadth 
& Proportion of viewed lines receiving at least two visits 
& $M=0.925$ 
& $M=0.880$ 
& $0.040^{*}$ 
& $-0.31$ 
& ASRS-positive participants revisited a smaller proportion of viewed lines; this effect was driven by snippet \#2 ($p<.001$, $r=-0.53$). \\ \midrule

Re-reading time proportion 
& Fraction of code-viewing time from return visits 
& $M=0.881$ 
& $M=0.851$ 
& $0.469$ 
& $-0.11$ 
& No group difference; both groups spent most code-viewing time on return visits. \\ \midrule

Within-group scanpath distance
& Normalized Levenshtein distance between scanpath pairs
& $M=0.759$
& $M=0.786$
& $0.046^{*}$
& --
& ASRS-positive participants had more varied scanpaths across individuals (Snippet \#1). \\

\bottomrule
\end{tabularx}
\begin{flushleft}
\scriptsize
\textit{Note.} All tests are Mann--Whitney \textit{U} tests except within-group scanpath distance, which uses a participant-label permutation test \cite{tangPermutationTestGroups2012}. Aggregate values are shown unless otherwise noted. {$^*$Unadjusted} $p < 0.05$.
\end{flushleft}
\end{table*}

\subsection*{\RQC}
\subsubsection*{\textbf{Approach}}
To answer RQ3, we examined whether ASRS screening status was associated with differences in how participants navigated and re-read code during comprehension. Whereas RQ2 examined visual attention to functional code categories, RQ3 focused on the ordered sequence of code-line visits. Our approach involved computing metrics commonly used in analyses of scanpaths and eye-movement fixation sequences \cite{cristinoScanMatchNovelMethod2010, Park2024, andersonRecurrenceQuantificationAnalysis2013, Busjahn2015, tangPermutationTestGroups2012,sharafiPracticalGuideConducting2020a,Sharafi2015,hauserEyeTrackingMetrics2018}.

We first extracted fixation sequences from the individual fixation files for each participant and snippet exported from Gazepoint Analysis. Each fixation was associated with its corresponding line-level AOI. A fixation sequence refers to the ordered series of fixations that a participant makes while viewing a particular snippet. Next, we constructed a line-level scanpath for each participant-snippet pair by representing the participant's gaze behavior as an ordered sequence of code lines visited. Consecutive fixations on the same code line were collapsed into a single visit, following conventions used in prior code-reading scanpath studies \cite{Busjahn2015,petersonVisuallyAnalyzingStudents2019}.
From these line-level scanpath sequences, we computed the following metrics:

(1) \textbf{Scanpath length}: the total number of code-line visits in the fixation sequence; 
(2) \textbf{Forward transition rate}: the proportion of transitions from a line to a later line in the snippet; 
(3) \textbf{Regression distance}: the average number of lines moved during backward transitions; 
(4) \textbf{Transition entropy}: the diversity of line-to-line transitions, with lower entropy indicating more repetitive transition patterns; 
(5) \textbf{Recurrence rate}: {the proportion of all pairs of line-visit positions $(i,j)$, where $i < j$, in which the participant visited the same code line. Consecutive fixations on the same line were first collapsed into a single visit; RQA was then applied to this collapsed sequence  ~\cite{andersonRecurrenceQuantificationAnalysis2013}.}
(6) \textbf{Revisit breadth}: the proportion of viewed lines that were visited more than once; 
(7) \textbf{Re-reading time proportion}: the proportion of viewing time spent during return visits; 
(8) \textbf{Trigram diversity}: the diversity of consecutive three-line visit patterns; 
(9) \textbf{Within-group sequence similarity}: similarity among same-group fixation sequences, using normalized Levenshtein distance. ~\cite{cristinoScanMatchNovelMethod2010,tangPermutationTestGroups2012}.

\noindent For participant-level metrics, we compared ASRS-negative and ASRS-positive participants using Mann--Whitney U tests and report rank-biserial correlation ($r_{rb}$) as the effect size. Within-group sequence similarity was computed using normalized Levenshtein distances among participants within each group. {We compared within-group scanpath similarity using a participant-label permutation test (n = 20,000), following Tang et al.~\cite{tangPermutationTestGroups2012}. This test accounts for the fact that scanpath pairs sharing the same participant are not independent.}

\subsubsection*{\textbf{Results}}
Table~\ref{tab:navigation-metrics} compares scanpath and transition metrics, with several navigation measures showing similarity across ASRS groups. No group differences were found for scanpath length, forward transition rate, regression distance, re-reading time proportion, or trigram diversity. The groups showed comparable line-visit counts, movement direction, backward movement distance, rereading time, and three-step visits.

However, the groups differed on measures characterizing repetition and the distribution of visits across code lines. ASRS-positive participants exhibited lower transition entropy in three of the five snippets, higher categorical recurrence ($p=0.020$, $r_{rb}=0.350$), and lower revisit breadth ($p=0.040$, $r_{rb}=-0.310$). These findings indicate greater repetition of line identities and a smaller proportion of viewed lines receiving multiple visits among ASRS-positive participants. 

{Within-group sequence similarity differed for Snippet \#1 ($p = 0.046$). Higher normalized Levenshtein distances indicated less within-group scanpath similarity among ASRS-positive participants.}

{\textbf{Java-experience sensitivity analysis.} After excluding students with less than one year of Java experience, the recurrence-rate difference remained similar ($r_{rb} = 0.348$ compared to $0.350$ in the full sample; $p = 0.044$). When adjusting for Java experience, novice status was not significantly associated with recurrence rate ($p = 0.425$), and the ASRS-status effect was no longer statistically significant ($p = 0.098$).}

\begin{rqsummary}
\noindent\textbf{RQ3 Summary.} 
ASRS-positive participants showed greater line repetition, revisited a smaller proportion of viewed lines, and repeated more transition patterns in three snippets.
\end{rqsummary}

\section{Discussion}
\label{Section:discussion}

Task accuracy, completion time, and self-reported confidence did not consistently differ between the two groups (RQ1). However, the groups approached their visual attention and structured their navigation in distinct ways (RQ2, RQ3). This distinction is important because similar results can hide differences in how programmers approach code. For example, ASRS-positive participants more often answered the exception-handling question correctly, while ASRS-negative participants spent more time looking at those lines. Suggesting more attention to an area does not always lead to a better understanding, as developers may use different strategies to arrive at the right answer. Findings indicate eye tracking can reveal process differences that would be difficult to detect from task outcomes, surveys, or interviews alone. Neurodiversity in software engineering should not automatically be seen as a deficit, different navigation methods can yield similar results.

ASRS-positive participants showed reduced visual engagement with exception handling and return statements, all which are key cues for tracking execution (RQ2). Despite this, they did not perform worse on comprehension tasks, suggesting that less focus on these elements does not mean poorer performance. This may indicate that ASRS-positive participants allocate their efforts differently, similar to differences in error monitoring observed in prior ADHD research~\cite{shielsSelfRegulationADHDRole2010,baloghPostErrorSlowingPatients2016,vanmeelAdaptiveControlDeficits2007,marquardtEventRelatedPotentialERPCorrelates2018}. 

This interpretation is supported by the scanpath results, which showed that ASRS-positive participants had greater repetition in their gaze patterns, while a smaller proportion of the code lines they viewed were revisited (RQ3). This reading behavior may reflect a selective context-recovery strategy, a potential alternative strategy for managing the cognitive demands of code comprehension rather than a lack of it. This interpretation aligns with prior work showing programmers with ADHD report varied, individualized strategies for managing attention and workflow~\cite{liebelChallengesStrengthsStrategies2024,newmanGetMeGroove2025b}. {These findings can be considered alongside Stern et al.'s observations of repeated word reading in adults with ADHD \cite{Stern2024}. However, greater recurrence during code reading does not necessarily indicate inattention, particularly given the different task demands and measures. Our results instead raise the possibility that different visual navigation patterns can accompany similar task performance, a hypothesis requiring further investigation.}

\subsection{Implications}

\noindent\textbf{For Computing Educators.}  Our work highlights opportunities to improve how program comprehension is taught:
\begin{itemize}
    \item \textbf{Assess reasoning, not reading style.} Both ASRS-positive and ASRS-negative students performed similarly despite different reading approaches. Educators should avoid favoring one reading pattern as the best way to understand code, as differences in attention and navigation do not necessarily reflect comprehension quality.
    \item \textbf{Support strategic rereading.} ASRS-positive students revisited the same lines more often while covering fewer distinct lines overall suggesting a more selective rereading pattern rather than simply more rereading overall. Educators should recognize that repeated returns to code may be part of how some students maintain or recover context during comprehension and could encourage students to note key values or annotate lines to support rereading.
    \item \textbf{Make control-transfer points explicit.} ASRS-positive participants paid less attention to control-transfer statements. When demonstrating code tracing, educators should explicitly flag these lines to check student understanding.
    \item \textbf{Teach multiple code-reading strategies explicitly.}  ASRS-positive participants achieved broadly comparable outcomes but differed in where they looked and how they revisited code. Educators can support this by teaching multiple code-reading strategies, such as execution tracing, exception-path checking, return-value anchoring, etc.
\end{itemize}

\noindent\textbf{Neurodiversity-aware software engineering research.}
Studies should measure both task outcomes and behavioral processes, as similar performance does not necessarily imply that participants used the same cognitive or behavioral approach. In our study, ASRS-positive and ASRS-negative participants achieved broadly comparable task outcomes, yet their gaze behavior differed in how they allocated attention to code structures and how they revisited previously viewed lines. This suggests that research relying only on correctness, completion time, or confidence may overlook important differences in developers' strategies and effort.

\noindent \textbf{Tool Builders.}
Findings show that ASRS-positive students tended to revisit the same lines more repeatedly while returning to a smaller proportion of the lines they had viewed, suggesting a selective rereading pattern. Editors should support multiple ways of reading code and include features that reduce working-memory load and make execution-tracking information easy to recover, such as highlighting return statements, exception paths, and pinning key lines and notes.

\section{Threats To Validity}
\label{Section:threats}

Our use of ASRS v1.1 serves as a screening tool rather than a clinical diagnostic assessment, so we refer to participants as ASRS-positive or ASRS-negative instead of ADHD or non-ADHD. {An ASRS-negative result does not rule out an existing ADHD diagnosis, as screening status reflects recent symptom reporting rather than diagnostic history.} While ADHD symptoms are on a spectrum, our analysis uses a binary classification for clearer comparisons; larger samples would be needed for more detailed studies. {We did not assess whether participants were familiar with the ASRS questionnaire. Prior familiarity may have influenced their responses and, consequently, their screening classification.} Eye-tracking metrics like fixation count and dwell time serve as proxies for cognitive processing but may not fully capture comprehension dynamics. Eye-tracking data quality also depends on tracker precision, calibration, fixation filtering, and gaze mapping, and spatial errors may affect AOI assignment. {Fixed snippet order may have introduced practice and fatigue effects.} {Although some pilot study participants had ADHD, their feedback led only to procedural improvements. We do not consider this a co-design study, as individuals with ADHD were not involved in formulating the research questions, designing stimuli, analyzing data, interpreting results, or reporting findings.} 

Our study examined CS students reading short Java code snippets in a controlled eye-tracking environment. Therefore, the findings may not generalize to professional developers, other programming languages, different programming paradigms, larger codebases {with multiple files}, or more real-world programming tasks. In addition, the laboratory setting, with controlled lighting, no notifications, and no IDE support, differs from realistic programming environments and likely led to more focused reading than would occur in practice. Participation was voluntary, and the recruitment materials referenced attention and code reading. This may have attracted more students with ADHD-related traits and may limit generalizability. {Further, compensation for participating (course credit or food voucher) may have also influenced participant motivation but was not accounted for in the analyses.}

Differences in participant demographics or prior exposure to similar code may influence code-reading behavior independently of ASRS grouping. Additionally, task difficulty and participant fatigue may affect gaze behavior, while co-occurring neurodevelopmental conditions (e.g., autism) may complicate attribution solely to ADHD.
Finally, because this was an exploratory study with multiple gaze metrics, snippets, and code-structure comparisons, we did not treat individual significant tests as confirmatory evidence. The results should be interpreted as exploratory patterns that require replication with larger and more diverse samples.

\section{Conclusion \& Future Work}
\label{Section:conclusion}
We present, to our knowledge, the first eye-tracking study examining ADHD symptom screening status in source code comprehension. Using quantitative gaze analysis, we found that ASRS-positive and ASRS-negative participants achieved comparable task outcomes, but differed in how they visually engaged with code. ASRS-positive participants tended to show lower visual engagement with exception-handling and return-statement lines, and their gaze was more concentrated on the same code lines. These results suggest that task accuracy alone may miss meaningful differences in how such programmers inspect, verify, and recover information while reading code. Our future work will examine how programmers with ADHD symptoms engage with specific code structures, such as exception handling, to better understand how individualized reading strategies interact with critical program constructs.

\bibliographystyle{ieeetr}
\bibliography{main}

\end{document}